\documentclass[reprint,superscriptaddress,
amsmath,
amssymb,
aps,
prl,
longbibliography,
floatfix,
]{revtex4-2}

\usepackage[justification=Justified, format=plain, font=small]{caption}
\usepackage[justification=Justified, format=plain, font=small]{subcaption}

\usepackage{braket}
\usepackage[normalem]{ulem}
\usepackage{appendix}

\usepackage{iftex}
\ifpTeX
  \PassOptionsToPackage{dvipdfmx}{graphicx}
  \PassOptionsToPackage{dvipdfmx}{hyperref}
\fi
\usepackage{graphicx}
\usepackage{dcolumn}
\usepackage{bm}
\usepackage[hypertexnames=false,colorlinks=true, linkcolor=blue, urlcolor=blue,citecolor=blue]{hyperref}

\usepackage{color}
\usepackage{here}
\usepackage{txfontsb}
\usepackage{mathcomp}
\usepackage{dsfont}
\usepackage{physics}
\usepackage{amsmath,amssymb,mathtools,bm}
\usepackage{enumitem}
\usepackage{bbm}
\usepackage{mathrsfs}
\usepackage{orcidlink}

\usepackage{bibunits}
\defaultbibliographystyle{apsrev4-2}

\definecolor{mygray}{gray}{0.7}

\hypersetup{colorlinks=true,linkcolor=blue,citecolor=blue,urlcolor=blue}

\def\tum{{Technical University of Munich, TUM School of Natural Sciences, Physics Department, 85748 Garching, Germany}}
\def\mcqst{{Munich Center for Quantum Science and Technology (MCQST), Schellingstr. 4, 80799 M{\"u}nchen, Germany}}
\def\utokyo{Department of Applied Physics, the University of Tokyo, 7-3-1 Hongo, Bunkyo-ku, Tokyo 113-8656, Japan}
\newcommand{\TUM}{\affiliation{\tum}}
\newcommand{\MCQST}{\affiliation{\mcqst}}
\newcommand{\UTOKYO}{\affiliation{\utokyo}}

\begin{document}

\title{Isometric Tensor Networks for Local Two-Dimensional Stabilizer States}
  \author{Kaito Kobayashi\,\orcidlink{0000-0002-7869-3164}}
  \UTOKYO \TUM \MCQST
  \author{Frank Pollmann\,\orcidlink{0000-0003-0320-9304}}
  \TUM\MCQST
\date{\today}

\begin{abstract}
    Isometric tensor network states (isoTNS) impose local isometry constraints that simplify tensor contractions and allow for efficient sequential quantum state preparation, properties not guaranteed by general two-dimensional tensor networks. 
    However, their expressive power remains incompletely understood, with exact representations known for only a few classes of states.
    Here we prove by explicit construction that every two-dimensional stabilizer state whose full stabilizer group has bounded-range generators admits an exact isoTNS representation with system-size-independent bond dimensions. 
    We further show that this representability is preserved under finite-depth local-unitary deformations, thereby extending the reach of exact isoTNS representations to a broad family of stabilizer and nonstabilizer many-body states.
\end{abstract}

\maketitle

{\it Introduction.} 
---Tensor networks encode quantum many-body states in interconnected tensors whose virtual bond dimensions control the number of parameters and bound entanglement across spatial cuts~\cite{Verstraete:AdvPhys:2008,Orus:AnnPhys:2014,Cirac:RevModPhys:2021}.
In one dimension, matrix product states (MPS) and algorithms such as the density matrix renormalization group enable highly accurate calculations of ground states and low-energy properties~\cite{White:PRL:1992,Vidal:PRL:2003,Schollwock:RevModPhys:2005,Hastings:JStatMech:2007}.
In two dimensions (2D), however, exact contraction of general tensor networks is \(\#P\)-hard~\cite{Schuch:PRL:2007}, and practical calculations typically rely on approximate contraction schemes~\cite{Verstraete:2004,Verstraete:PRL;2006,Jordan:PRL:2008,Lubasch:PRB:2014,Vanderstraeten:PRB:2016}.

Isometric tensor network states (isoTNS) address this difficulty by requiring local tensors to be isometries~\cite{Zaletel:PRL:2020,Haghshenas:PRB:2020,Wu:PRB:2023,Malz:PRXQuantum:2025,Yantao:PRXQ:2025,Benjamin:PRB:2026,Kobayashi:arXiv:2025}. 
This allows tensors to cancel against their conjugates, substantially simplifying network contractions.
These isometries also enable sequential state preparation using unitary gates and initialized ancillas~\cite{Schon:PRL:2005,Slattery:arXiv:2021,Wei:PRL:2022,Chen:PRB:2024}.
However, these advantages rely on structural constraints beyond those imposed by bond dimensions alone, making the expressive power of isoTNS nontrivial to characterize.
Numerical studies suggest that isoTNS can describe a broad range of states~\cite{Sheng-Hsuan:PRB:2022,Wilhelm:PRB:2023,Dai:PRL:2025}, yet analytical understanding remains largely incomplete.
In particular, exact isoTNS constructions have been established for only a limited set of state families, notably string-net fixed-point wave functions~\cite{Levin:PRB:2005,Soejima:PRB:2020,Liu:PRR:2024,Julian:PRB:2025,Julian:PRL:2026}.

In this work, we focus on stabilizer states~\cite{Gottesman:1997}, which are central to quantum error correction~\cite{Kitaev:2003,Dennis:2002,Bombin:PRL:2006}, measurement-based quantum computation~\cite{Raussendorf:PRL:2001,Raussendorf:PRA:2003}, and efficient classical simulation of Clifford circuits~\cite{Aaronson:PRA:2004}.
By explicit construction, we prove that every local 2D stabilizer state, i.e., one whose stabilizer group has geometrically local generators, can be represented exactly by an isoTNS with bond dimensions bounded independently of system size.
The resulting network consists of local Clifford isometries whose vertical orientation alternates between neighboring columns, forming an alternating isoTNS (alt-isoTNS)~\cite{Yantao:PRXQ:2025}.
Its horizontal and vertical bond dimensions are bounded by \(2^{O(r)}\) and \(2^{O(r^2)}\), respectively, for generators of diameter at most \(r\).
We further obtain exact isoTNS representations for nonstabilizer states generated by applying finite-depth local unitary circuits to local stabilizer states.
These results substantially expand the scope of isoTNS for studying quantum many-body physics and quantum information science.

{\it Model.} 
---We consider a 2D square lattice of \(N=N_x\times N_y\) sites, each hosting one qubit, with open boundary conditions (see End Matter~\hyperref[app:A]{A} for a cylinder and a torus).
The same argument applies to other 2D lattices that can be embedded in a square grid while preserving locality~\cite{suppl}.
The local Pauli stabilizer Hamiltonian is 
\begin{equation}
    \mathcal{H} = \sum_a \frac{I-g_a}{2}= \sum_a \frac{I-\epsilon_a \sigma_a}{2}.
    \label{eq:stabilizer_hamiltonian}
\end{equation}
Here, \(g_a\) are Hermitian Pauli operators, and we assume that their common \(+1\) eigenspace is nontrivial.
This implies that all \(g_a\) mutually commute, so they generate a stabilizer group and \(\mathcal{H}\) is frustration free.
We further assume that the \(g_a\) are local, with support diameters bounded by \(r=O(1)\).
The local generators may vary spatially; in particular, we do not rely on translation invariance, under which a reduction to copies of the toric code has been established~\cite{Bombin:NJP:2012,Bombin:CMP:2014,Haah:JMP:2021}.
For simplicity, we work with \textit{phase-free} Pauli operators \(\sigma_a\), obtained by dropping the signs \(\epsilon_a\in\{\pm1\}\) from the corresponding \textit{phase-full} operators \(g_a = \epsilon_a \sigma_a\) while retaining their (anti)commutation relations. 
In this representation, multiplication amounts to adding the \(X\) and \(Z\) exponents on each qubit modulo two.
This gives a simple counting bound: on a \(2^n\)-dimensional qubit space, at most \(2n\) phase-free Pauli operators can be independent, i.e., such that no nontrivial product of them is proportional to the identity.

We first assume a unique ground state, whose
stabilizer group has rank \(N\).
Choosing \(N\) independent local generators from Eq.~\eqref{eq:stabilizer_hamiltonian}, we work with \(\mathcal{S}=\langle\sigma_1,\ldots,\sigma_N\rangle\).
At the end, we restore the prescribed signs to obtain the target ground state, whose stabilizer group is \(\mathcal{G}=\langle\epsilon_1\sigma_1,\ldots,\epsilon_N\sigma_N\rangle\).
For a degenerate ground space, End Matter~\hyperref[app:B]{B} constructs an orthonormal stabilizer basis whose members have the same isoTNS form.

\begin{figure}[t!]
    \centering
    \includegraphics[width=\hsize]{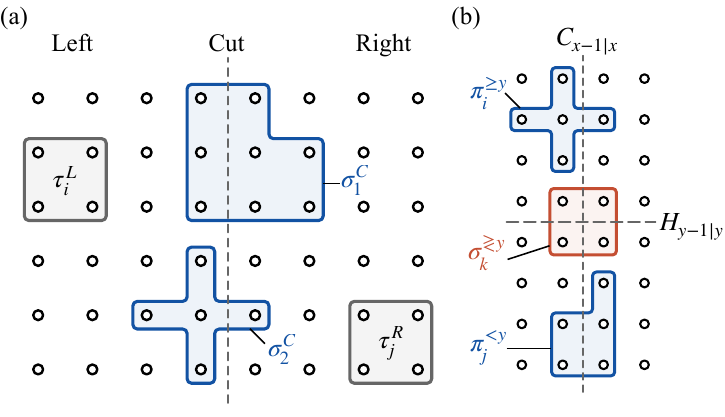}
    \caption{
    (a) A vertical cut partitioning the lattice into left and right regions.
    Gray contours show one-sided stabilizers \(\tau_i^L\) and \(\tau_j^R\), and blue contours show local crossing generators \(\sigma_k^C\in\mathcal{S}^C\) of diameter at most \(r\).
    (b) A vertical cut \(C_{x-1|x}\) and a horizontal cut \(H_{y-1|y}\). 
    Both \(\pi_i^{\geq y}\) and \(\pi_j^{<y}\) (blue) cross \(C_{x-1|x}\) but lie above and below \(H_{y-1|y}\), respectively. 
    The original generator \(\sigma_k^{\gtrless y}\) (red) crosses both cuts. 
    }
    \label{fig1}
\end{figure}

{\it Single cut.} 
---We first introduce a cut between neighboring columns, dividing the lattice into left (\(L\)) and right (\(R\)) regions with \(n_L\) and \(n_R=N-n_L\) qubits, respectively [Fig.~\ref{fig1}(a)].
For \(\alpha=L,R\), let \(\mathcal{S}^{\alpha}=\langle\tau^\alpha_1,\dots,\tau^\alpha_{m_\alpha}\rangle\) be the stabilizer subgroup supported entirely in region \(\alpha\).
These independent generators may be products of the original \(\sigma_a\), since multiplication can cancel their action on one side.
We then extend this set to generate \(\mathcal{S}\) by successively adding original \(\sigma_a\) whenever they are independent of those already chosen.
The added generators define the crossing stabilizer subgroup \(\mathcal{S}^C=\langle\sigma_1^C,\ldots,\sigma_{m_C}^C\rangle\). 
Thus, \(\mathcal{S}=\langle \mathcal{S}^L,\mathcal{S}^R,\mathcal{S}^C\rangle\) and \(N=m_L+m_R+m_C\).
All crossing generators \(\sigma_i^C\) are supported in a strip of width at most \(2r\) and height \(N_y\), so 
the counting bound gives \(m_C=O(rN_y)\).

We define \(\mathrm{res}_\alpha(s)\) as the part of the Pauli operator \(s\) acting on region \(\alpha\). 
For example, \(\sigma^C_i=\mathrm{res}_L(\sigma^C_i)\mathrm{res}_R(\sigma^C_i)\) and \(\tau_i^\alpha=\mathrm{res}_\alpha(\tau_i^\alpha)\).
Since all stabilizers commute, \(\tau^\alpha_i\) commutes with \(\mathrm{res}_\alpha(\sigma^C_j)\).
However, \(\mathrm{res}_\alpha(\sigma^C_i)\) and \(\mathrm{res}_\alpha(\sigma^C_j)\) can anticommute.
By the choice of the crossing generators, no nontrivial product of their restrictions \(\mathrm{res}_\alpha(\sigma^C_j) \) belongs to \(\mathcal{S}^\alpha\).

The \(m_\alpha\) independent generators of \(\mathcal{S}^\alpha\) define a common eigenspace of dimension \(2^{n_\alpha-m_\alpha}\). 
The restrictions of the crossing generators induce \(m_C\) independent Pauli actions on this eigenspace. 
The counting bound gives \(m_C\leq 2(n_\alpha-m_\alpha)\). 
Since \(m_C=n_L+n_R-m_L-m_R\), we obtain \(n_L-m_L=n_R-m_R=:q\) and \(m_C=2q\)~\cite{Fattal:2004}. 
Therefore, on each side, products of the \(2q\) independent restrictions form the full phase-free Pauli group on the \(q\) effective qubits. 
Since any two products of crossing generators commute globally, their left restrictions anticommute if and only if their right restrictions do.
Thus, products that define \(q\) Pauli pairs on the left also define \(q\) Pauli pairs on the right.
Denoting the physical operators realizing the \(j\)th pair on side \(\alpha\) by \(\bar X_j^\alpha\) and \(\bar Z_j^\alpha\), we write
\begin{equation}
    \begin{aligned}
        \mathcal{S}^C
        &=\langle
        \bar{X}_{1}^L\bar{X}_{1}^R,
        \bar{Z}_{1}^L\bar{Z}_{1}^R,
        \dots,
        \bar{X}_{q}^L\bar{X}_{q}^R,
        \bar{Z}_{q}^L\bar{Z}_{q}^R
        \rangle.
        \label{eq:crossing_generators}
    \end{aligned}
\end{equation}

Below, we prepare the state sequentially from left to right.
To describe the intermediate state at cut \(C\), we track the crossing stabilizers that relate the processed region \(L\) to the unprocessed region \(R\). 
Their right restrictions act as Pauli operators on \(q\) effective qubits, so we introduce a \(q\)-qubit virtual space \(V_C\) to represent this action.
We write \(X_i^V\) and \(Z_i^V\) for the virtual counterparts of the physical Pauli operators \(\bar X_i^R\) and \(\bar Z_i^R\), respectively.
With this identification, the intermediate state on \(L\otimes V_C\) must satisfy the left-only stabilizers in \(\mathcal S^L\) and the crossing constraints \(\bar X_i^L X_i^V\) and \(\bar Z_i^L Z_i^V\).

{\it Decomposition along the cut.} 
---Since \(\bar X_i^R\) and \(\bar Z_i^R\) are products of restrictions of crossing generators, they may extend over many rows.
We next choose a new Pauli basis according to the spatial support of the crossing stabilizers.
The new Pauli pairs redefine the virtual qubits, yielding a tensor product decomposition of \(V_C\) along the cut.

We first select the generators \(\{\sigma_i^C\}\) of \(\mathcal{S}^C\) from bottom to top, testing each original generator at the highest row in its support.
For a horizontal cut \(H_{y-1|y}\) between rows \(y-1\) and \(y\) [Fig.~\ref{fig1}(b)], let \(\mathcal{S}^{\geq y}=\langle\{\pi_i^{\geq y}\}\rangle\) and \(\mathcal{S}^{<y}=\langle\{\pi_i^{<y}\}\rangle\) denote subgroups of \(\mathcal{S}^C\) supported entirely above and below the cut, respectively. 
Their generators \(\pi_i^{\geq y}\) and \(\pi_i^{<y}\) are independent and may be products of \(\sigma_j^C\).
We extend these generators to an independent generating set of \(\mathcal{S}^C\) by successively adding any \(\sigma_j^C\) that lies outside the subgroup generated so far.
Denoting the added generators by \(\{\sigma_i^{\gtrless y}\}\), we obtain \(\mathcal{S}^C =\langle\{ \pi^{\geq y}_i\},\{ \pi^{<y}_i\},\{ \sigma^{\gtrless y}_i\}\rangle\).
Since the added generators are independent and supported within distance \(r\) of both cuts, the counting bound gives \(\lvert\{\sigma_i^{\gtrless y}\}\rvert=O(r^2)\).

We now extract Pauli pairs from the right restrictions of elements of \(\mathcal{S}^{<y}\).
Whenever two generators \(s,t\in\mathcal{S}^{<y}\) have anticommuting right restrictions, we take \(\mathrm{res}_R(s)\) and \(\mathrm{res}_R(t)\) as the Pauli operators \(\bar{X}^R\) and \(\bar{Z}^R\).
We then multiply the other remaining generators of \(\mathcal{S}^C\) by appropriate products of \(s\) and \(t\) so that their right restrictions commute with this pair.
These multiplications may change the support of individual generators, but those in \(\mathcal{S}^{<y}\) remain supported below the horizontal cut.
We repeat the procedure until no further pair can be extracted from \(\mathcal{S}^{<y}\). 
Each extracted pair defines \((X^V,Z^V)\) on one virtual qubit, and we denote the Hilbert space of these qubits by \(V_{C,<y}\).

Once extraction stops, the right restrictions of the unextracted generators of \(\mathcal{S}^{<y}\) commute with one another and with all extracted pairs. 
They therefore commute with the right restrictions of all elements of \(\mathcal{S}^{<y}\), and also with those of \(\mathcal{S}^{\geq y}\) by spatial separation.
Since the right restrictions of \(\mathcal{S}^C\) generate the full Pauli group on the \(q\) effective qubits, every nontrivial product of the remaining right restrictions must anticommute with at least one \(\mathrm{res}_R(\sigma_i^{\gtrless y})\).
This bounds the number of independent unextracted generators by \(\lvert\{\sigma_i^{\gtrless y}\}\rvert=O(r^2)\).

We next apply the same extraction process to the horizontal cut \(H_{y|y+1}\).
Since \(\mathcal{S}^{<y}\subseteq\mathcal{S}^{<y+1}\), we can begin with the pairs extracted from \(\mathcal{S}^{<y}\) and then extract additional pairs from the remaining generators of \(\mathcal{S}^{<y+1}\).
This gives \(V_{C,<y+1}\simeq V_{C,<y}\otimes V_{C,y}^{\uparrow}\), where \(V_{C,y}^{\uparrow}\) contains \(q_{C,y}^{\uparrow}\) virtual qubits.
To bound the number of new pairs, note that \(\mathcal{S}^{<y}\) consists precisely of the elements of \(\mathcal{S}^{<y+1}\) acting trivially on row \(y\). 
The newly added generators therefore have independent restrictions to row \(y\).
Since all elements of \(\mathcal{S}^C\) are supported in the strip of width \(2r\) around \(C\), these restrictions act on at most \(2r\) sites, so by the counting bound at most \(4r\) generators are added.
Each added generator can increase the number of extractable pairs by at most one, so \(q_{C,y}^{\uparrow}=O(r)\).

We repeat this upward decomposition along the cut.
At the upper boundary, \(\mathcal{S}^{<N_y+1}=\mathcal{S}^C\), so all \(q\) Pauli pairs are extracted.
Applying the same construction from top to bottom, including the initial selection of crossing generators, gives a downward decomposition.
We can therefore write
\begin{equation}
    V_C\simeq
    \bigotimes_{y=1}^{N_y}V_{C,y}^{\uparrow}
    \simeq
    \bigotimes_{y=1}^{N_y}V_{C,y}^{\downarrow}.
    \label{eq:horizontal_decomposition}
\end{equation}
The virtual qubits in \(V_{C,y}^{\uparrow}\) and \(V_{C,y}^{\downarrow}\) are defined by Pauli pairs extracted from the right restrictions of stabilizers supported on rows \(1,\ldots,y\) and \(y,\ldots,N_y\), respectively.
Each factor contains only \(q_{C,y}^{\uparrow,\downarrow}=O(r)\) virtual qubits.

\begin{figure}[t!]
    \centering
    \includegraphics[width=\hsize]{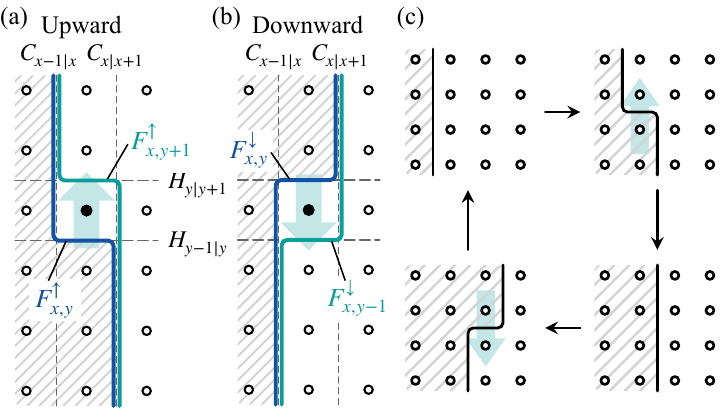}
    \caption{
    (a, b) Upward and downward frontier updates.
    Blue and teal curves show the frontier before and after processing \(Q_{x,y}\) (filled), respectively. 
    Hatching marks previously processed sites. 
    (c) 
    Alternating sweeps, clockwise from the upper left.  
    The pattern repeats under the column shift \(x\mapsto x+2\).
    }
    \label{fig2}
\end{figure}

{\it Frontier move.} 
---We construct the target state one site at a time, proceeding column by column from left to right.
During an upward sweep through column \(x\), just before processing the physical qubit \(Q_{x,y}\) at site \((x,y)\), we have completed all columns to the left of \(x\) and all sites below row \(y\) in column \(x\).
The frontier separating the processed and unprocessed regions is
\begin{equation}
    F_{x,y}^\uparrow:=C_{x-1|x,\geq y}\cup H_{x,y-1|y}\cup C_{x|x+1,<y},
    \label{eq:frontier_up}
\end{equation}
as illustrated in Fig.~\ref{fig2}(a).
Here, \(C_{x-1|x,\geq y}\) denotes the portion of the cut between columns \(x-1\) and \(x\) at rows \(y,\ldots,N_y\), with analogous notation for the other two segments.

Applying the single-cut construction to the bipartition defined by \(F^\uparrow_{x,y}\) gives the virtual space \(V_{F^\uparrow_{x,y}}\). 
We then decompose this virtual space as
\begin{equation}
    V_{F_{x,y}^\uparrow}\simeq
    \left(\bigotimes_{k=y}^{N_y}V^\downarrow_{C_{x-1|x},k}\right)
    \otimes v_{x,y}\otimes
    \left(\bigotimes_{k=1}^{y-1}V^\uparrow_{C_{x|x+1},k}\right).
    \label{eq:frontier_decomposition}
\end{equation}
Above \(H_{y-1|y}\), the frontier coincides with \(C_{x-1|x}\), so the downward decomposition of \(\mathcal S^{\geq y}\) gives the Pauli pairs defining the first factor. 
Below \(H_{y-1|y}\), the upward decomposition of \(\mathcal S^{<y}\) at \(C_{x|x+1}\) similarly gives the third factor. 
Each decomposition leaves only \(O(r^2)\) independent generators unpaired.

By our choice of crossing generators at \(C_{x-1|x}\), \(\mathcal{S}^{\geq y}\) accounts for all original generators that cross this cut and are supported entirely in rows \(y,\ldots,N_y\), up to one-sided stabilizers supported in those rows. 
The analogous statement holds for \(\mathcal{S}^{<y}\) at \(C_{x|x+1}\) in rows \(1,\ldots,y-1\).
The remaining frontier-crossing terms have support on both sides of \(H_{y-1|y}\). 
By locality and the counting bound, at most \(O(r^2)\) of them can be independent. 
In Eq.~\eqref{eq:frontier_decomposition}, the middle factor \(v_{x,y}\) captures the remaining virtual qubits associated with these terms and the generators left unpaired above and below the cut. 
It therefore contains \(q_{x,y}=O(r^2)\) virtual qubits.

Processing \(Q_{x,y}\) moves the frontier from \(F_{x,y}^\uparrow\) to \(F_{x,y+1}^\uparrow\) [Fig.~\ref{fig2}(a)].
The new virtual space admits a decomposition of the same form as Eq.~\eqref{eq:frontier_decomposition}.
The two decompositions share the factors \(\bigotimes_{k>y}V^\downarrow_{C_{x-1|x},k}\) and \(\bigotimes_{k<y}V^\uparrow_{C_{x|x+1},k}\), both defined by Pauli pairs with no support on \(Q_{x,y}\).
We seek a map that leaves these common factors unchanged and acts on the remaining factors as
\begin{equation}
    A^\uparrow:V_{C_{x-1|x},y}^\downarrow\otimes v_{x,y}
    \longrightarrow
    Q_{x,y}\otimes V_{C_{x|x+1},y}^\uparrow\otimes v_{x,y+1}.
    \label{eq:map_onestep_up}
\end{equation}

Let \(R\) and \(R'\) be the unprocessed regions before and after the update, respectively, so that \(R=Q_{x,y}\cup R'\). 
As the frontier passes \(Q_{x,y}\), stabilizers that were right-only in \(R\) and act on \(Q_{x,y}\) become crossing or left-only stabilizers.
These are precisely the stabilizer constraints newly encountered at this step.
We select an independent set of these constraints by extending an independent generating set of \(\mathcal S^{R'}\) to one for \(\mathcal S^R\).
The \(m_R-m_{R'}\) added generators have independent restrictions to the single qubit \(Q_{x,y}\), so the counting bound limits their number to two.
Correspondingly, the output in Eq.~\eqref{eq:map_onestep_up} has \(m_R-m_{R'}\) more qubits than the input.
We therefore adjoin ancilla qubits to the input so that its dimension matches that of the output, and denote the extended map by \(U^\uparrow\).

To construct \(U^\uparrow\), we specify its action on the input Pauli generators.
Let \((X_j^V,Z_j^V)\) denote the Pauli pairs of the input virtual space \(V_{C_{x-1|x},y}^\downarrow\otimes v_{x,y}\), excluding the ancillas.
We decompose the physical representative \(\bar X_j^R\) of \(X_j^V\) as \(\bar{X}_j^R = \mathrm{res}_{R}(\prod\sigma_i^C)=\mathrm{res}_{Q_{x,y}}(\prod\sigma_i^C)\mathrm{res}_{R'}(\prod\sigma_i^C)\).
Of these, \(\mathrm{res}_{R'}(\prod\sigma_i^C)\) commutes with the physical Pauli operators defining the virtual factors shared by the two frontiers, because these operators commute with \(\bar X_j^R\) and have no support on \(Q_{x,y}\). 
The virtual representative of \(\mathrm{res}_{R'}(\prod\sigma_i^C)\) therefore has support only on \(V_{C_{x|x+1},y}^{\uparrow}\otimes v_{x,y+1}\).
Let \(X_k^{V'},Z_k^{V'}\) denote the Pauli operators on these output virtual qubits, and let \(\bar X_k^{R'},\bar Z_k^{R'}\) denote the corresponding physical operators on \(R'\).
We can write
\(\mathrm{res}_{R'}(\prod\sigma_i^C)=\tilde{\tau}_j^{R'}\prod_k (\bar X_k^{R'})^{a_{jk}} (\bar Z_k^{R'})^{b_{jk}}\), where \(a_{jk},b_{jk}\in\{0,1\}\) and \(\tilde{\tau}_j^{R'}\in\mathcal{S}^{R'}\) is the right-only factor at the new cut. 
We omit this factor when carrying the crossing constraint forward and therefore seek a map \(U^\uparrow\) satisfying
\begin{equation}
    U^\uparrow X_j^{V} (U^\uparrow)^\dagger
    =
    \mathrm{res}_{Q_{x,y}}\left(\prod\sigma_i^C\right)
    \otimes
    \prod_k(X_k^{V'})^{a_{jk}}(Z_k^{V'})^{b_{jk}},
    \label{eq:Pauli_mapping}
\end{equation}
and analogously for \(Z_j^V\).

To complete the construction of \(U^\uparrow\), we 
assign one input ancilla to each of the \(m_R-m_{R'}\) added generators. 
For each such generator \(s\), we define
\begin{equation}
    U^\uparrow Z_{\mathrm{anc}}(U^\uparrow)^\dagger
    =
    \mathrm{res}_{Q_{x,y}}(s)
    \otimes
    \prod_k(X_k^{V'})^{c_{k}}(Z_k^{V'})^{d_{k}},
    \label{eq:ancilla_map}
\end{equation}
applying the same argument to \(\operatorname{res}_{R'}(s)\) with \(c_k,d_k\in\{0,1\}\).
We choose the image of each \(X_{\mathrm{anc}}\) to anticommute with the corresponding operator in Eq.~\eqref{eq:ancilla_map} and to commute with all other assigned images.
Together with Eq.~\eqref{eq:Pauli_mapping}, these assignments map one complete set of Pauli generators to another while preserving all commutation and anticommutation relations.
This transformation can therefore be implemented by a Clifford unitary \(U^\uparrow\)~\cite{Dehaene:PRA:2003}.
\(A^\uparrow\) is obtained from \(U^\uparrow\) by initializing each ancilla in the \(+1\) eigenstate of \(Z_{\mathrm{anc}}\) and is therefore a Clifford isometry.

{\it 2D isoTNS representation.}
---By Eqs.~\eqref{eq:frontier_decomposition} and \eqref{eq:map_onestep_up}, an upward frontier sweep through column \(x\) starts with the downward decomposition \(\bigotimes_{k=1}^{N_y}V^{\downarrow}_{C_{x-1|x},k}\) and ends with the upward decomposition \(\bigotimes_{k=1}^{N_y}V^{\uparrow}_{C_{x|x+1},k}\).
Repeating this sweep in the next column would therefore require converting the upward decomposition into a downward decomposition, a potentially nonlocal change of virtual basis.

This discrepancy can be avoided by sweeping the next column downward.
We define the downward frontier as
\begin{equation}
    F_{x,y}^\downarrow:=C_{x-1|x,\leq y}\cup H_{x,y|y+1}\cup C_{x|x+1,>y},
    \label{eq:frontier_down}
\end{equation}
as shown in Fig.~\ref{fig2}(b).
Following the same argument as for Eq.~\eqref{eq:map_onestep_up}, we obtain the downward isometry
\begin{equation}
    A^\downarrow:V_{C_{x-1|x},y}^\uparrow\otimes v_{x,y}
    \longrightarrow
    Q_{x,y}\otimes V_{C_{x|x+1},y}^\downarrow\otimes v_{x,y-1},
    \label{eq:map_onestep_down}
\end{equation}
which moves the frontier from \(F_{x,y}^\downarrow\) to \(F_{x,y-1}^\downarrow\).
A downward sweep starts with the upward decomposition and ends with the downward decomposition. 
Thus, the virtual bases of successive columns match when the sweep direction alternates.

Figure~\ref{fig2}(c) illustrates the sequence of frontier moves.
At the left boundary, \(L\) is empty and there are no virtual qubits. 
Each frontier move preserves the existing constraints by Eq.~\eqref{eq:Pauli_mapping} and imposes the new ones by Eq.~\eqref{eq:ancilla_map}. 
By induction, the intermediate state on \(L\otimes V_F\) satisfies the left-only stabilizers and the crossing constraints with right restrictions represented on \(V_F\). 
At the final frontier, \(L\) is the entire lattice, so the physical state has the desired phase-free stabilizer group.

Finally, we restore the prescribed signs.
Since the commuting generators \(\sigma_i\) are independent, for each \(i\) there exists a Pauli operator that anticommutes with \(\sigma_i\) and commutes with all other generators. 
Applying the corresponding operator for each mismatched sign yields the target state stabilized by \(\mathcal{G}\).
Each correction is a tensor product of one-qubit Pauli operators and can be absorbed into the physical legs without changing the bond dimensions or the isometric properties.

\begin{figure}[t!]
    \centering
    \includegraphics[width=\hsize]{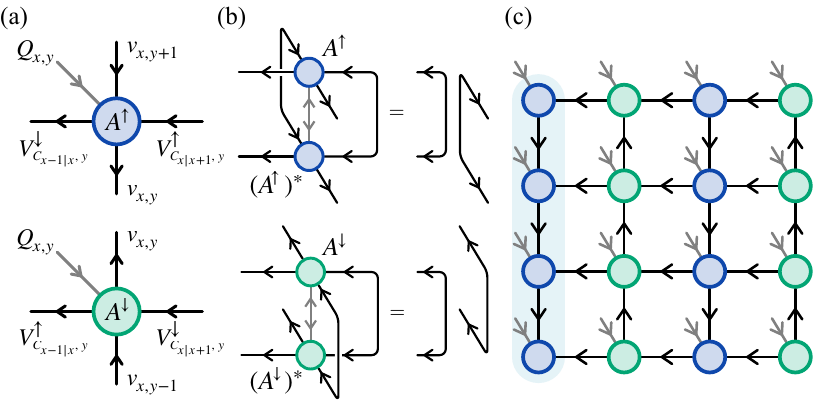}
    \caption{
    (a) Isometries \(A^\uparrow\) and \(A^\downarrow\) and
    (b) their isometry conditions. 
    (c) The resulting alt-isoTNS, with the orthogonality surface in the leftmost column (light blue) and the orthogonality center at the lower-left site.
    }
    \label{fig3}
\end{figure}

Applied in sweep order, the local Clifford isometries define a state-preparation circuit of depth \(O(N_xN_y)\). 
Each isometry can be represented by a tensor [Fig.~\ref{fig3}(a)], with arrows indicating the isometry conditions [Fig.~\ref{fig3}(b)].
These tensors form an exact isoTNS representation of the target state, as shown in Fig.~\ref{fig3}(c).
Its
horizontal and vertical bond dimensions satisfy \(\chi_{\mathrm{h}}\le 2^{O(r)}\) and \(\chi_{\mathrm{v}}\le 2^{O(r^2)}\), respectively.
The alternating sweep directions produce the alternating pattern of vertical isometry arrows, which is characteristic of alt-isoTNS~\cite{Yantao:PRXQ:2025}, in contrast to the uniform vertical orientation of uni-isoTNS~\cite{Zaletel:PRL:2020}. 
In the horizontal direction, the isometry arrows all point toward a single column called the orthogonality surface, chosen here to be the leftmost column.
Along this surface, the vertical arrows point toward the lower-left tensor, which is called the orthogonality center.
These structures are central to efficient computation with isoTNS, and in End Matter~\hyperref[app:C]{C}, we present the construction with the orthogonality surface in any column.
In the Supplemental Material, we demonstrate this isoTNS construction for the \((6.6.6)\) color code~\cite{Bombin:PRL:2006,Landahl:arXiv:2011,Kubica:NewJPhys:2015,Chamberland:NewJPhys:2020,suppl}, obtaining \(\chi_{\mathrm{h}}\leq 8\) and \(\chi_{\mathrm{v}}\leq 16\) for all code distances.
Simulation code implementing our algorithm is available in Ref.~{\csname @fileswfalse\endcsname\cite{Kobayashi:zenodo}}.

{\it Finite-depth unitary circuits.} 
---Our result extends to nonstabilizer states obtained by applying a local unitary circuit of depth \(D\) to a local stabilizer state, where each gate acts on qubits within distance \(\ell\) of one another.
We first regroup the physical indices according to the assignment rule in End Matter~\hyperref[app:D]{D}, which assigns each physical qubit to a vertex within distance \(D\ell\) of its original site.
The stabilizer generators then have support diameters at most \(r+2D\ell\), and each vertex carries at most \((D\ell+1)(2D\ell+1)\) qubits.
Treating the qubits assigned to each vertex as its local physical space, we apply the alt-isoTNS construction described above.
The maximum bond dimension of the resulting network satisfies \(\chi_0\leq 2^{O((r+2D\ell)^2)}\), since the qubits assigned to any region of linear size \(O(r+2D\ell)\) originate from a region of the same order.

We then apply the unitary gates layer by layer.
The assignment rule ensures that each gate acts on physical indices carried by a single tensor and can therefore be absorbed into that tensor.
After each layer, we transfer the physical indices along virtual bonds to the tensors where the next gates act.
If no further gate acts on an index, we return it to its original site.
These transfers can be implemented by identity maps without violating the local isometry conditions.
Each bond carries at most \((D\ell+1)(2D\ell+1)\) additional qubits (End Matter~\hyperref[app:D]{D}), so the maximum bond dimension of the final network satisfies \(\chi_{\mathrm{final}}\leq \chi_{0} 2^{(D\ell+1)(2D\ell+1)}\) independently of system size.

{\it Conclusion.} 
---Our results substantially expand the known scope of isoTNS by establishing exact representations for all local 2D stabilizer states with system-size-independent bond dimensions.
For numerical applications, these exact representations provide a starting point for variational isoTNS calculations as the Hamiltonian is tuned away from a solvable stabilizer limit.
More broadly, future work on isoTNS may draw on the rich body of insights and techniques developed in stabilizer theory.

We have also shown that finite-depth local unitary circuits preserve this representability even when they produce nonstabilizer states, for which the stabilizer formalism offers no general guarantee of efficient classical simulation.
Conjugating a local stabilizer Hamiltonian by such a circuit yields a local, frustration-free commuting-projector Hamiltonian.
String-net states, another class known to admit exact isoTNS representations~\cite{Soejima:PRB:2020}, also have parent Hamiltonians of this form~\cite{Levin:PRB:2005}. 
These examples motivate future research on exact isoTNS representations for ground states of more general 2D Hamiltonians in this class.

By Stinespring dilation, a finite-depth local quantum channel can be implemented by a finite-depth local unitary circuit with initialized ancillas.
Mixed states generated by applying such channels to local stabilizer states therefore admit exact purified isoTNS representations with bounded bond dimensions~\cite{Wilhelm:PRB:2023}.
Such states arise in studies of quantum error correction, mixed-state topological order, and decoherence-induced phase transitions~\cite{Sang:PRX:2024,Fan:PRXQuantum:2024,Sala:PRB:2024,Wang:PRXQuantum:2025,Lessa:PRXQuantum:2025}.
Investigating these phenomena using isoTNS is a natural next step.

{\it Acknowledgments.}
---
The authors thank Benjamin Sappler, Yukitoshi Motome, and J. Ignacio Cirac for fruitful discussions. 
K.K. was supported by the Program for Leading Graduate Schools (MERIT-WINGS) and JST BOOST (No.~JPMJBS2418). 
This work was supported by the European Research Council (ERC) under the European Union's Horizon 2020 research and innovation program under Grant Agreements No.~771537 and No.~851161, the Deutsche Forschungsgemeinschaft (DFG, German Research Foundation) under Germany's Excellence Strategy EXC-2111-390814868, TRR360-492547816, and the Munich Quantum Valley, which is supported by the Bavarian state government with funds from the Hightech Agenda Bayern Plus.

{\it Data availability.}
---Simulation code implementing our algorithm is available on Zenodo~\cite{Kobayashi:zenodo}.

{\it Use of AI tools.}
---ChatGPT (OpenAI; GPT-5.6 and GPT-6) was used to assist with algebraic consistency checks, code development, and language editing. 
All AI-assisted material was reviewed and revised by the authors, who take full responsibility for the content.

\bibliography{bibtex}

\clearpage

\section*{End Matter}

\phantomsection
\label{app:A}
\textit{\textbf{A: Extension to periodic boundary conditions.}}
---We first extend our construction to a cylinder with periodic boundary conditions in the \(y\) direction.
During an upward sweep through column \(x\), rows \(1,\ldots,y-1\) meet rows \(y,\ldots,N_y\) at both \(H_{y-1|y}\) and \(H_{N_y|1}\), so generators that wrap across \(H_{N_y|1}\) give an additional contribution to the estimate of \(q_{x,y}\). 
By locality, this contribution comes from \(O(r^2)\) sites near the intersection of column \(x\) with \(H_{N_y|1}\), so the counting bound still gives \(q_{x,y}=O(r^2)\).

Making the \(x\) direction periodic as well gives a torus. 
The bipartition between columns \(1,\ldots,x\) and the remaining columns now has two vertical interfaces, \(C_{x|x+1}\) and \(C_{N_x|1}\). 
We treat the two interfaces together and assign a single virtual space to the bipartition as a whole.
As on the cylinder, each vertical bond carries \(O(r^2)\) virtual qubits.
For the horizontal-bond estimate, we count sites within distance \(r\) of the cut in each row. 
On the torus, counting both interfaces gives at most \(4r\) sites per row, so each horizontal bond still carries \(O(r)\) virtual qubits.
Therefore, the bounds \(\chi_{\mathrm{h}}\leq 2^{O(r)}\) and \(\chi_{\mathrm{v}}\leq 2^{O(r^2)}\) hold on both the cylinder and the torus.

\phantomsection
\label{app:B}
\textit{\textbf{B: Degenerate ground spaces.}}
---We now consider a stabilizer Hamiltonian whose phase-free stabilizer group \(\mathcal{S}\) has rank \(N-k\).
Its ground space has dimension \(2^k\).
We construct an orthonormal stabilizer basis of this ground space such that every basis state has an exact alt-isoTNS with bond dimensions bounded independently of system size.
For this purpose, we add \(k\) independent commuting Pauli constraints, completing \(\mathcal{S}\) to a rank-\(N\) stabilizer group \(\mathcal{T}\).
The added Pauli operators fix the logical degrees of freedom but need not be local; thus, an arbitrary choice may increase the required bond dimensions.
Here we show how to choose these operators such that, at every sweep frontier, the crossing generators of \(\mathcal{T}\) can be taken from the original local Hamiltonian generators \(\sigma_a\).
This preserves the locality bounds required to apply the construction in the main text to the selected state.

Let \(L_t\) consist of the first \(t\) sites processed in the sweep, with \(L_0=\varnothing\) and \(L_N\) the entire lattice.
Starting from \(\mathcal{M}_0=\mathcal{S}\), we construct \(\mathcal{M}_t\) from \(\mathcal{M}_{t-1}\) as follows.
At step \(t\), we repeatedly add a Pauli operator supported entirely in \(L_t\) that commutes with the current group but does not belong to it.
Once no further such operator can be added, we denote the resulting group by \(\mathcal{M}_t\).
This gives \(\mathcal{S}=\mathcal{M}_0\subseteq\mathcal{M}_1\subseteq\cdots\subseteq\mathcal{M}_N=:\mathcal{T}\).
Because \(L_N\) is the entire lattice, the final group \(\mathcal{T}\) is a maximal commuting Pauli subgroup and therefore has rank \(N\).
The construction thus adds exactly \(k\) independent generators to \(\mathcal{S}\).

Consider the frontier after processing the first \(t\) sites, so that the left region is \(L=L_t\).
Let \(\mathcal{M}_t^L\) and \(\mathcal{T}^L\) denote the left-only stabilizer subgroups of \(\mathcal{M}_t\) and \(\mathcal{T}\), respectively, and let \(\mathcal{T}^R\) denote the right-only subgroup of \(\mathcal{T}\).
Since \(\mathcal{M}_t\subseteq\mathcal{T}\), we have \(\mathcal{M}_t^L\subseteq\mathcal{T}^L\).
As in the main text, we choose crossing generators \(\sigma_a^C\) from the original Hamiltonian generators so that \(\mathcal{S}=\langle\mathcal{S}^L,\mathcal{S}^R,\mathcal{S}^C\rangle\), with \(\mathcal{S}^C=\langle\{\sigma_a^C\}\rangle\).
The group \(\mathcal{M}_t\) is generated by these three subgroups and the generators added up to step \(t\).
Every generator added up to step \(t\) is supported entirely in \(L_t\) and hence belongs to \(\mathcal{M}_t^L\).
Since \(\mathcal{S}^L\subseteq\mathcal{M}_t^L\) and the elements of \(\mathcal{S}^R\) have trivial left restrictions, we obtain
\begin{equation}
    \mathrm{res}_L(\mathcal{M}_t)
    =\{\mathrm{res}_L(m):m\in\mathcal{M}_t\}
    =
    \left\langle
    \mathcal{M}_t^L,\,
    \left\{\mathrm{res}_L(\sigma_a^C)\right\}
    \right\rangle.
    \label{eq:res_L_Mt}
\end{equation}

We next show that \(\mathrm{res}_L(\mathcal{T})=\mathrm{res}_L(\mathcal{M}_t)\).
Take any \(s\in\mathcal{T}\), and let \(\{\pi_i\}\) be independent generators of \(\mathrm{res}_L(\mathcal{M}_t)\).
Suppose, for contradiction, that \(\mathrm{res}_L(s)\notin\mathrm{res}_L(\mathcal{M}_t)\).
Then \(\{\pi_i\}\cup\{\mathrm{res}_L(s)\}\) is an independent set of Pauli operators on \(L\).
We can therefore choose a Pauli operator \(u\) on \(L\) that commutes with every \(\pi_i\) but anticommutes with \(\mathrm{res}_L(s)\).
Since \(u\) acts only on \(L\), it commutes with \(\mathcal{M}_t\) but anticommutes with \(s\).
Every element of \(\mathcal{M}_t\subseteq\mathcal{T}\) commutes with \(s\), so \(u\notin\mathcal{M}_t\).
We thus obtain a contradiction: since \(u\) is supported entirely in \(L_t\) and commutes with \(\mathcal{M}_t\), the stopping condition requires \(u\in\mathcal{M}_t\), whereas we have just shown that \(u\notin\mathcal{M}_t\).
Hence, \(\mathrm{res}_L(s)\in\mathrm{res}_L(\mathcal{M}_t)\) for every \(s\in\mathcal{T}\).
Together with \(\mathcal{M}_t\subseteq\mathcal{T}\), this establishes the claimed equality.

Combining this result with Eq.~\eqref{eq:res_L_Mt}, we can therefore express the left restriction of any \(s\in\mathcal{T}\) as
\begin{equation}
    \mathrm{res}_L(s)=\tau^L\,\mathrm{res}_L\left(\prod \sigma_a^C\right),
\end{equation}
where \(\tau^L\in\mathcal{M}_t^L\subseteq\mathcal{T}^L\) and \(\prod \sigma_a^C\) is a product of original Hamiltonian generators that cross the frontier.
The operator \(\tau^R:=s\tau^L\prod \sigma_a^C\) belongs to \(\mathcal{T}\) and acts trivially on \(L\), so \(\tau^R\in\mathcal{T}^R\).
Thus, \(s=\tau^L (\prod \sigma_a^C )\tau^R\), and hence \(\mathcal{T} = \langle \mathcal{T}^{L}, \mathcal{T}^{R}, \mathcal{S}^C\rangle\).
At every sweep frontier, the crossing generators can therefore be chosen to retain the locality bound of the original Hamiltonian.
The construction in the main text then yields an exact isoTNS representation with the same bond-dimension bounds.

Finally, we restore the prescribed signs of the Hamiltonian stabilizers as in the main text.
The \(2^k\) sign assignments for the \(k\) added generators specify \(2^k\) mutually orthogonal stabilizer states, forming a basis of the ground space.

\phantomsection
\label{app:C}
\textit{\textbf{C: Position of the orthogonality surface.}}
---In an isoTNS, local computations are efficient at the orthogonality center, and efficient evaluation of local observables away from the surface is not guaranteed~\cite{Malz:PRXQuantum:2025}.
The positions of the orthogonality surface and center should therefore be chosen according to the desired operation.
Along the surface, the center can be moved exactly by successive QR or singular value decompositions~\cite{Cirac:RevModPhys:2021}.
By contrast, moving the orthogonality surface generally requires approximation at fixed bond dimensions, and representability at one position does not by itself guarantee representability at other positions~\cite{Zaletel:PRL:2020,Sheng-Hsuan:PRB:2022}.

We show that, for the local 2D stabilizer states considered in the main text, the orthogonality surface can be placed in any column while keeping all bond dimensions bounded.
To orient the horizontal arrows toward the chosen column from both sides, we use the original left-pointing isometries \(A^{\uparrow,\downarrow}\) together with right-pointing isometries \(B^{\uparrow,\downarrow}\) obtained by reversing the sweep.
The resulting right-to-left sweep uses left restrictions of crossing stabilizers and the corresponding virtual space \(W_C\), in place of right restrictions and \(V_C\).
We thus obtain \(B^{\uparrow,\downarrow}\) as the counterparts of the isometries in Eqs.~\eqref{eq:map_onestep_up} and \eqref{eq:map_onestep_down}:
\begin{equation}
    \begin{aligned}
        B^\uparrow:\;&
        W^\downarrow_{C_{x|x+1},y}\otimes w_{x,y}
        \longrightarrow
        Q_{x,y}\otimes
        W^\uparrow_{C_{x-1|x},y}\otimes w_{x,y+1},\\
        B^\downarrow:\;&
        W^\uparrow_{C_{x|x+1},y}\otimes w_{x,y}
        \longrightarrow
        Q_{x,y}\otimes
        W^\downarrow_{C_{x-1|x},y}\otimes w_{x,y-1}.
    \end{aligned}
    \label{eq:surface_B}
\end{equation}
Here \(w_{x,y}\) is the remaining virtual factor, defined analogously to \(v_{x,y}\) in Eq.~\eqref{eq:frontier_decomposition}.
An argument analogous to that leading to Eqs.~\eqref{eq:Pauli_mapping} and \eqref{eq:ancilla_map} shows that \(B^{\uparrow,\downarrow}\) are Clifford isometries with bounded horizontal and vertical bond dimensions.

We then fix a column \(x\) and consider the blocks \(B_1\cdots B_{x-1}^\uparrow B_x^\downarrow\) and \(A_{x+1}^\downarrow A_{x+2}^\uparrow\cdots A_{N_x}\).
Here, \(A_j^{\uparrow,\downarrow}\) and \(B_j^{\uparrow,\downarrow}\) denote the isometries obtained by contracting along column \(j\).
The alternating sweep patterns are chosen independently on the two sides.
By construction, the \(B\)-block maps \(W_{C_{x|x+1}}\) isometrically into the subspace fixed by the left-only stabilizers, and the \(A\)-block does the same for \(V_{C_{x|x+1}}\) on the right. 
Since \(q=n_L-m_L=n_R-m_R\), each input space and its corresponding stabilizer subspace have the same dimension \(2^q\). 
Each block is therefore a unitary map onto the corresponding stabilizer subspace and sends an orthonormal input basis to an orthonormal basis of that subspace.
Since the target state lies in the tensor product of the two stabilizer subspaces, it admits the exact expansion in these bases
\begin{equation}
    B_1\cdots B_{x-1}^\uparrow B_{x}^\downarrow \Lambda A_{x+1}^\downarrow A_{x+2}^\uparrow\cdots A_{N_x},
    \label{eq:lambda_expansion}
\end{equation}
where \(\Lambda\) is the coefficient tensor.

At each row \(k\), the horizontal legs of \(\Lambda\) carry \(W^\uparrow_{C_{x|x+1},k}\) on the left and \(V^\uparrow_{C_{x|x+1},k}\) on the right, both defined by the upward decomposition. 
Since the left and right restrictions of the crossing stabilizers obey identical commutation relations, we can perform the upward decomposition on both sides using the same crossing generating set and the same products of generators to define the corresponding virtual Pauli pairs.
With this choice, the corresponding generators act on each virtual pair as \(X^WX^V\) and \(Z^WZ^V\), so \(\Lambda_k\) pairs the virtual qubits in \(W^\uparrow_{C_{x|x+1},k}\) with their counterparts in \(V^\uparrow_{C_{x|x+1},k}\) in each row.
We then have \(\Lambda=\bigotimes_k\Lambda_k\), so every vertical bond of \(\Lambda\) has dimension one.

Finally, we contract \(B_x^\downarrow\) with \(\Lambda\) in Eq.~\eqref{eq:lambda_expansion} to form \(\Lambda_x=B_x^\downarrow\Lambda\).
We regard \(\Lambda_x\) as a vertical MPS by grouping the physical and horizontal legs at each row into one site.
Since \(\Lambda\) factorizes over rows, this contraction does not increase the vertical bond dimensions of \(B_x^\downarrow\).
Successive exact singular value decompositions put \(\Lambda_x\) into canonical form with its orthogonality center at any chosen row, making column \(x\) the orthogonality surface.

\begin{figure}[b!]
    \centering
    \includegraphics[width=\hsize]{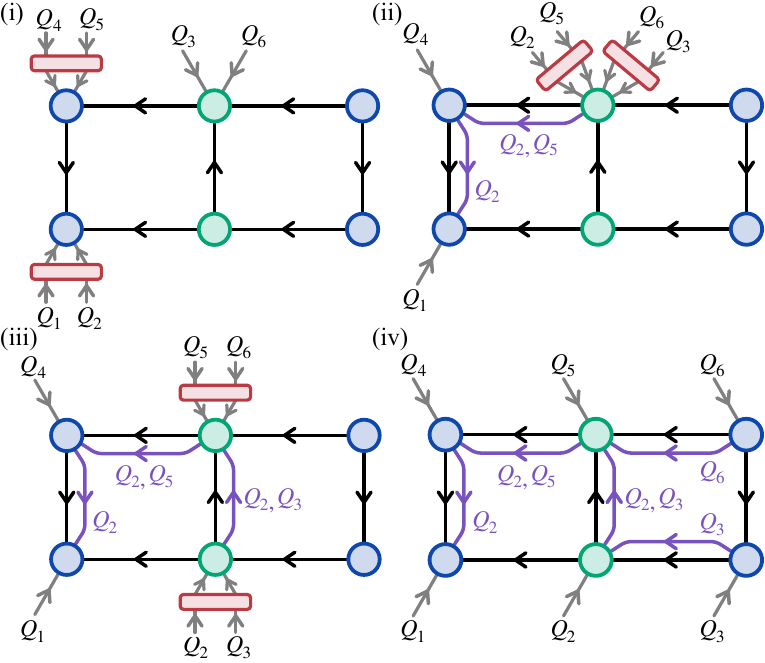}
    \caption{
        Application of the depth-3 local unitary circuit \(U=(U_{2,3}U_{5,6})(U_{2,5}U_{3,6})(U_{1,2}U_{4,5})\) on a \(3\times 2\) lattice.
        Panels (i)–(iv) show the initial assignment of physical indices and the network after each layer.
        Physical indices \(Q_i\) are transferred along additional virtual bonds shown in purple; red boxes indicate the gates to be applied next.
        Each additional bond carries at most two qubits, increasing the maximum bond dimension by at most a factor of \(4\).
    }
    \label{fig4}
\end{figure}

\phantomsection
\label{app:D}
\textit{\textbf{D: Applications of finite-depth circuits.}}
---To extend the construction to finite-depth circuits, we determine the initial and intermediate assignments of physical indices from the full circuit.
We then construct an alt-isoTNS representation of the initial stabilizer state using the resulting initial assignment.
Some tensors may carry several physical indices, while others carry none.
The physical indices needed for each gate are transferred along virtual bonds and brought together at a single tensor.
Each gate can then be absorbed into that tensor without violating its isometry condition.
Figure~\ref{fig4} illustrates this procedure with a simple example.

With the orthogonality surface on the leftmost column, the assignment rule is as follows.
(i) Assign each physical index to its original lattice site and begin with the last circuit layer.
(ii) For each gate in the current layer, identify the vertices currently carrying the physical indices on which it acts.
Choose the leftmost column containing any of these vertices.
(iii) Within that column, select the lowest of these vertices if the vertical isometry arrows point downward, or the highest if they point upward.
(iv) Reassign all physical indices involved in the gate to this vertex.
Indices unaffected by the layer remain at their current vertices.
(v) Proceed to the preceding layer and repeat steps (ii)--(iv) until all layers have been processed.

This rule ensures that each physical index can be transferred along a path opposite to the isometry arrows.
These transfers are implemented by identity maps, and the additional bonds are grouped with the existing virtual bonds, preserving the isometry conditions.
The maximum distance between a physical index and its original site increases by at most \(\ell\) per layer and is therefore bounded by \(D\ell\).
Since horizontal transfers are directed to the right, the original sites of the physical indices passing through a given bond span at most \(D\ell+1\) columns and \(2D\ell+1\) rows.
Hence at most \((D\ell+1)(2D\ell+1)\) physical indices can pass through each bond, yielding the bond-dimension bound stated in the main text.

\clearpage

\setcounter{equation}{0}
\setcounter{figure}{0}
\setcounter{table}{0}
\renewcommand{\theequation}{S\arabic{equation}}
\renewcommand{\thefigure}{S\arabic{figure}}
\renewcommand{\thetable}{S\arabic{table}}
\setcounter{section}{0}
\setcounter{secnumdepth}{2}

\onecolumngrid
\begin{center}
{\large Supplemental Material for}

\textbf{\large Isometric Tensor Networks for Local Two-Dimensional Stabilizer States}

\vskip\baselineskip
Kaito Kobayashi\(^{1,2,3}\) and Frank Pollmann\(^{2,3}\)
\par
{\it \(^1\)Department of Applied Physics, the University of Tokyo, 7-3-1 Hongo, Bunkyo-ku, Tokyo 113-8656, Japan} \\
{\it \(^2\)Technical University of Munich, TUM School of Natural Sciences, Physics Department, 85748 Garching, Germany} \\
{\it \(^3\)Munich Center for Quantum Science and Technology (MCQST), Schellingstr. 4, 80799 M{\"u}nchen, Germany} 
\par
(Dated: \today)
\par
\end{center}
\setcounter{page}{1}

\begin{bibunit}
\makeatletter
\def\@extra@binfo{.supp}
\def\@extra@b@citeb{.supp}
\@startbibunitorrelax
\if@filesw
  \immediate\write\@bibunitaux{\string\citation{apsrev42Control}}
\fi
\makeatother

\section{Example: triangular color code}
\label{sec:example_color_code}

\subsection{Setup}

\begin{figure*}[thbp]
    \centering
    \includegraphics[width=\hsize]{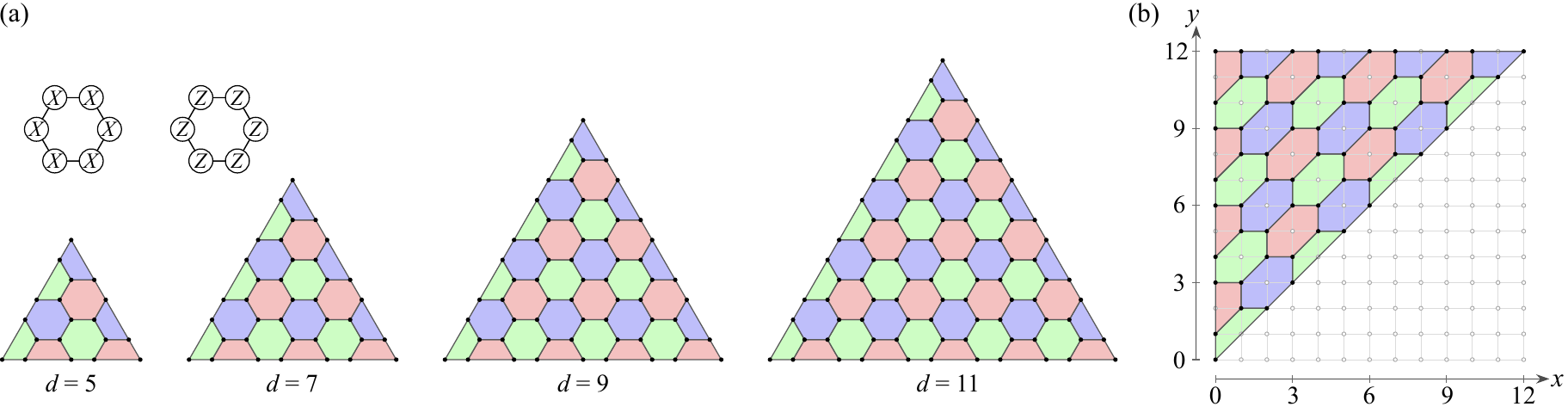}
    \caption{
    (a) Triangular patches of the \((6.6.6)\) color code with code distances \(d=5,7,9,11\). 
    Each vertex carries one physical qubit, and the colors indicate the three-coloring of the faces. 
    The two hexagons at the upper left illustrate the \(X\)- and \(Z\)-type stabilizers of a bulk face.
    (b) Square-grid embedding of the \(d=9\) patch using the coordinates in Eq.~\eqref{eq:cc_lattice}. 
    Filled dots mark physical qubits, and open circles mark unoccupied grid points.
    }
    \label{figS1}
\end{figure*}

We illustrate the alt-isoTNS construction for the color code, defined on a two-dimensional lattice with three-colorable faces~\cite{Bombin:PRL:2006,Landahl:arXiv:2011,Kubica:NewJPhys:2015,Chamberland:NewJPhys:2020}.
We focus on the \((6.6.6)\) color code on a triangular patch of the honeycomb lattice. 
For odd code distance \(d\geq5\), the code encodes one logical qubit in \(N=(3d^2+1)/4\) physical qubits.
The setup is shown in Fig.~\ref{figS1}(a). 
Each face is colored red, blue, or green, although the construction below does not use the face colors.

To apply the square-lattice construction of the main text, we use the square-grid coordinates shown in Fig.~\ref{figS1}(b). 
The physical qubits occupy a subset of the grid points. 
At each unoccupied grid point, the physical index has dimension one.
We define integer coordinates \((x,y)\), with \(y\) increasing upward, and denote the physical sites and faces by
\begin{equation}
    \begin{aligned}
        \Lambda_v&=\{(x,y):0\leq x\leq y\leq 3(d-1)/2,\quad x+y\not\equiv2\pmod3\},\\
        \Lambda_f&=\{(x,y):0\leq x\leq y\leq 3(d-1)/2,\quad x+y\equiv2\pmod3\}.
    \end{aligned}
\label{eq:cc_lattice}
\end{equation}
There is one qubit at each site in \(\Lambda_v\).
For each face \(f=(x,y)\in\Lambda_f\), we define its support by 
\begin{equation}
    \partial f=\Lambda_v\cap\{(x-1,y-1),(x,y-1),(x-1,y), (x+1,y),(x,y+1),(x+1,y+1)\},
    \label{eq:cc_face_support}
\end{equation}
which corresponds to the set of qubits that lie on the boundary of the face \(f\).
The stabilizer Hamiltonian for the color code is defined as
\begin{equation}
    \mathcal H=\sum_{f\in\Lambda_f}\sum_{\alpha=X,Z}\frac{I-B_f^\alpha}{2},
    \qquad
    B_f^X=\prod_{v\in\partial f}X_v,
    \qquad B_f^Z=\prod_{v\in\partial f}Z_v.
\end{equation}
These face constraints give \(N-1\) independent stabilizers, leaving one logical qubit.
The logical operators are given by products of \(X\) or \(Z\) operators along one boundary.
Although we provided a systematic way to treat degeneracy in End Matter~B, here we simply add the left-boundary logical operator to the generating set. 
Since this operator does not cross any straight vertical cut, it affects only the vertical bond dimensions in the leftmost column, which remain bounded by \(2^{O(r^2)}\).
Our target is the common \(+1\) eigenstate of the following \(N\) independent stabilizer generators:
\begin{equation}
    Z_{\mathrm{log}}=\prod_{(0,y)\in\Lambda_v}Z_{0,y},
    \qquad
    \mathcal{S}=\bigl\langle\{B_f^X,B_f^Z\}_{f\in\Lambda_f},Z_{\mathrm{log}}\bigr\rangle.
    \label{eq:cc_target_group}
\end{equation}
We generate the state by sweeping columns from left to right, upward for even \(x\) and downward for odd \(x\).

\subsection{Decomposition across a single cut}

Consider the straight cut \(C_{x|x+1}\), with \(0\leq x<3(d-1)/2\).
Since \(Z_{\mathrm{log}}\) is supported entirely on its left, the crossing generators can be chosen from the face operators.
All \(X\)-type restrictions commute with one another, as do all \(Z\)-type restrictions.
For an \(X\)-type face operator and a \(Z\)-type face operator, the right restrictions obey
\begin{equation}
    \mathrm{res}_R(B_f^X)\mathrm{res}_R(B_g^Z)=(-1)^{|\partial f\cap\partial g\cap R|}\mathrm{res}_R(B_g^Z)\mathrm{res}_R(B_f^X).
    \label{eq:cc_restricted_commutation}
\end{equation}
Thus, the two restrictions anticommute exactly when their supports overlap on an odd number of sites in \(R\).
We now label the crossing faces \(F_1,\ldots,F_{n_c}\) from bottom to top.
Equation~\eqref{eq:cc_face_support} shows that \(\mathrm{res}_R(B_{F_i}^X)\) anticommutes with \(\mathrm{res}_R(B_{F_{i-1}}^Z)\) and \(\mathrm{res}_R(B_{F_{i+1}}^Z)\) whenever these indices exist, and commutes with \(\mathrm{res}_R(B_{F_j}^Z)\) for \(|i-j|>1\).
It remains to specify the relation between \(\mathrm{res}_R(B_{F_i}^X)\) and \(\mathrm{res}_R(B_{F_i}^Z)\) belonging to the same face.
They act on the same set \(\partial F_i\cap R\), so they anticommute precisely when this set contains an odd number of qubits.
Checking the supports of faces that cross \(C_{x|x+1}\), we obtain the following three cases.
\begin{equation}
    \begin{array}{c|c}
     x \bmod 3 & \text{Face with odd }|\partial F_i\cap R|\\ \hline
     0&\text{None}\\
     1&F_1\\
     2&F_{n_c}
    \end{array}
    \label{eq:cc_crossing_face_cases}
\end{equation}
Thus the two restrictions from the same face commute throughout the first case; in the other two cases, they anticommute only at the indicated end of the ordered list.

We now use these relations to extract the Pauli pairs explicitly for the upward construction.
For \(x\equiv 0 \bmod 3\), the first two faces give two mutually commuting pairs,
\begin{equation}
    \bigl(\mathrm{res}_R(B_{F_1}^X),\mathrm{res}_R(B_{F_2}^Z)\bigr),
    \qquad   
    \bigl(\mathrm{res}_R(B_{F_2}^X),\mathrm{res}_R(B_{F_1}^Z)\bigr).
    \label{eq:cc_neighbor_pairs}
\end{equation}
Each pair defines one virtual qubit.
To make the remaining restrictions commute with both pairs, replace the third face generators, when present, by
\begin{equation}
    B_{F_3}^\alpha\longmapsto B_{F_1}^\alpha B_{F_3}^\alpha,
    \qquad 
    \alpha=X,Z.
    \label{eq:cc_neighbor_generator_update}
\end{equation}
The remaining operators obey the same neighbor commutation relations. 
We repeat the pair extraction in Eq.~\eqref{eq:cc_neighbor_pairs} and the generator update in Eq.~\eqref{eq:cc_neighbor_generator_update} until all pairs have been extracted.

For \(x\equiv 2 \bmod 3\), the same procedure leaves one final pair whose two members anticommute.
Therefore, in addition to the Pauli pairs obtained using Eqs.~\eqref{eq:cc_neighbor_pairs} and \eqref{eq:cc_neighbor_generator_update}, we find the final Pauli pair
\begin{equation}
    \left(
        \mathrm{res}_R (B_{F_{1}}^X B_{F_{3}}^X\cdots B_{F_{n_c}}^X),
        \mathrm{res}_R (B_{F_{1}}^Z B_{F_{3}}^Z\cdots B_{F_{n_c}}^Z)
    \right).
    \label{eq:x_2_mod_3}
\end{equation}

For \(x\equiv 1 \bmod 3\), we begin the extraction instead with the pair
\begin{equation}
    \bigl(\mathrm{res}_R(B_{F_1}^X),\mathrm{res}_R(B_{F_1}^Z)\bigr).
    \label{eq:cc_same_face_pair}
\end{equation}
To make the right restrictions of the \(F_2\) generators commute with the pair extracted in Eq.~\eqref{eq:cc_same_face_pair}, we replace \(B_{F_2}^\alpha\) by \(B_{F_1}^\alpha B_{F_2}^\alpha\) for \(\alpha=X,Z\).
The two operators
\begin{equation}
    \bigl(\mathrm{res}_R(B_{F_1}^XB_{F_2}^X),\mathrm{res}_R(B_{F_1}^ZB_{F_2}^Z)\bigr)
    \label{eq:cc_same_face_pair_2}
\end{equation}
anticommute with each other and therefore form the next Pauli pair.
Repeating this step extracts all pairs.

For an explicit example, we take \(C_{2|3}\), for which \(x\equiv2 \bmod 3\).
We denote its crossing faces by
\begin{equation}
    f_1,g_1,f_2,g_2,\ldots,g_{(d-1)/2-1},f_{(d-1)/2},
    \qquad
    f_j=(2,3j),\quad g_j=(3,3j+2).
    \label{eq:cc_crossing_chain}
\end{equation}
Table~\ref{fig:cc_explicit_qubits} lists the pairs obtained by repeating this procedure for \(d=5,7,9,11\).
Each row specifies one virtual qubit: its virtual Paulis \((X^V,Z^V)\) are represented by the right restrictions of the operators in the corresponding columns.
Specifically, for \(d=5\), the virtual space is represented as \(V_{C_{2|3}}\simeq V^\uparrow_{C_{2|3},6}\) with \(q^\uparrow_{C_{2|3},6}=3\).
For \(d=7\), the first two pairs are extracted at row \(6\); the next two pairs and the final pair are extracted at row \(9\).
Thus, \(V_{C_{2|3}}\simeq V^\uparrow_{C_{2|3},6}\otimes V^\uparrow_{C_{2|3},9}\) with \(q^\uparrow_{C_{2|3},6}=2\) and \(q^\uparrow_{C_{2|3},9}=3\).
The same procedure gives the decompositions for \(d=9\) and \(d=11\). 
Repeating the extraction from top to bottom gives the downward decomposition.

For completeness, we note that the same extraction on the three types of cuts gives:
\begin{equation}
    \begin{array}{c|cc}
     x\bmod3 & \max_y q^\uparrow_{C_{x|x+1},y}
                 & \max_y q^\downarrow_{C_{x|x+1},y}\\ \hline
     0&2&2\\
     1&1&2\\
     2&3&1
    \end{array}
    \label{eq:cc_general_row_counts}
\end{equation}
Thus each horizontal bond carries at most three virtual qubits, leading to \(\chi_{\mathrm{h}}\leq 8\) regardless of the code distance \(d\).

\begin{table}[t]
\centering
\begingroup
\normalsize
\setlength{\tabcolsep}{0pt}
\setlength{\arraycolsep}{3.5pt}
\renewcommand{\arraystretch}{1.25}

\begin{tabular}{@{}c@{\hspace{1.5em}}c@{\hspace{1.5em}}c@{\hspace{1.5em}}c@{}}
$d=5$ & $d=7$ & $d=9$ & $d=11$ \\[5pt]
\(\begin{array}[t]{@{}c|cc@{}}
 y & X\text{-type} & Z\text{-type} \\ \hline
 6 & B_{f_1}^X & B_{g_1}^Z \\[2pt]
 6 & B_{g_1}^X & B_{f_1}^Z \\[2pt]
 6 & B_{f_1}^X B_{f_2}^X
   & B_{f_1}^Z B_{f_2}^Z
\end{array}\)
&
\(\begin{array}[t]{@{}c|cc@{}}
 y & X\text{-type} & Z\text{-type} \\ \hline
 6 & B_{f_1}^X & B_{g_1}^Z \\[2pt]
 6 & B_{g_1}^X & B_{f_1}^Z \\[3pt] \hline
 9 & B_{f_1}^X B_{f_2}^X & B_{g_2}^Z \\[2pt]
 9 & B_{g_2}^X & B_{f_1}^Z B_{f_2}^Z \\[2pt]
 9 & B_{f_1}^X B_{f_2}^X B_{f_3}^X
   & B_{f_1}^Z B_{f_2}^Z B_{f_3}^Z
\end{array}\)
&
\(\begin{array}[t]{@{}c|cc@{}}
 y & X\text{-type} & Z\text{-type} \\ \hline
 6 & B_{f_1}^X & B_{g_1}^Z \\[2pt]
 6 & B_{g_1}^X & B_{f_1}^Z \\[3pt] \hline
 9 & B_{f_1}^X B_{f_2}^X & B_{g_2}^Z \\[2pt]
 9 & B_{g_2}^X & B_{f_1}^Z B_{f_2}^Z \\[3pt] \hline
 12 & B_{f_1}^X B_{f_2}^X B_{f_3}^X & B_{g_3}^Z \\[2pt]
 12 & B_{g_3}^X & B_{f_1}^Z B_{f_2}^Z B_{f_3}^Z \\[2pt]
 12 & B_{f_1}^X B_{f_2}^X B_{f_3}^X B_{f_4}^X
    & B_{f_1}^Z B_{f_2}^Z B_{f_3}^Z B_{f_4}^Z
\end{array}\)
&
\(\begin{array}[t]{@{}c|cc@{}}
 y & X\text{-type} & Z\text{-type} \\ \hline
 6 & B_{f_1}^X & B_{g_1}^Z \\[2pt]
 6 & B_{g_1}^X & B_{f_1}^Z \\[3pt] \hline
 9 & B_{f_1}^X B_{f_2}^X & B_{g_2}^Z \\[2pt]
 9 & B_{g_2}^X & B_{f_1}^Z B_{f_2}^Z \\[3pt] \hline
 12 & B_{f_1}^X B_{f_2}^X B_{f_3}^X & B_{g_3}^Z \\[2pt]
 12 & B_{g_3}^X & B_{f_1}^Z B_{f_2}^Z B_{f_3}^Z \\[3pt] \hline
 15 & B_{f_1}^X B_{f_2}^X B_{f_3}^X B_{f_4}^X & B_{g_4}^Z \\[2pt]
 15 & B_{g_4}^X & B_{f_1}^Z B_{f_2}^Z B_{f_3}^Z B_{f_4}^Z \\[2pt]
 15 & B_{f_1}^X B_{f_2}^X B_{f_3}^X B_{f_4}^X B_{f_5}^X
    & B_{f_1}^Z B_{f_2}^Z B_{f_3}^Z B_{f_4}^Z B_{f_5}^Z
\end{array}\)
\end{tabular}
\endgroup
\caption{
    Explicit Pauli pairs for the upward decomposition of \(V_{C_{2|3}}\).
    For each virtual qubit, the \(X\)- and \(Z\)-type stabilizer products are listed along with the extraction row \(y\).
    Their restrictions to \(R\) represent \(X^V\) and \(Z^V\), respectively.
}
\label{fig:cc_explicit_qubits}
\end{table}

\subsection{2D isoTNS representation}

We now illustrate how the frontier move of the main text determines the vertical factor \(v_{x,y}\) and the local tensor \(A^\uparrow_{x,y}\) during an upward sweep.
We first work out the tensors at \(Q_{0,0}\) and \(Q_{0,1}\), where the horizontal factors are trivial. 
We then consider \(Q_{0,3}\), where the first nontrivial horizontal factor appears.
Let \(R_t\) denote the set of physical sites that remain unprocessed after the first \(t\) physical sites in the sweep, and let \(V_t\) denote the full virtual space at the corresponding frontier.
Initially, \(R_0\) contains all physical sites. 
Since the grid point \((0,2)\) is empty, the first three physical sites in sweep order are \(Q_{0,0}\), \(Q_{0,1}\), and \(Q_{0,3}\). 
Thus, \(R_0=Q_{0,0}\cup R_1\), \(R_1=Q_{0,1}\cup R_2\), and \(R_2=Q_{0,3}\cup R_3\). 
We note that although \(Z_{\mathrm{log}}\) crosses the frontier after each of these three steps, its restriction to the processed sites coincides with that of \(B_{f_{1,1}}^Z\) after the first two steps and with that of \(B_{f_{1,1}}^Z B_{f_{1,4}}^Z\) after the third. 
It therefore adds no independent crossing generator, and we need not consider it separately in the three steps below.

At \(Q_{0,0}\), the face \(f_{1,1}\) has support \(\partial f_{1,1}=\{(0,0),(0,1),(1,2),(2,2)\}\).
Its two stabilizers are supported entirely in \(R_0\), and both become crossing stabilizers after this site is processed.
The restrictions of these two stabilizers to \(R_1\) give the following Pauli pair for the single virtual qubit in \(V_1\).
\begin{equation}
    \mathrm{res}_{R_1}(B_{f_{1,1}}^X)=X_{0,1}X_{1,2}X_{2,2} \longleftrightarrow X^{V_1},
    \qquad
    \mathrm{res}_{R_1}(B_{f_{1,1}}^Z)=Z_{0,1}Z_{1,2}Z_{2,2} \longleftrightarrow Z^{V_1}.
    \label{eq:cc_first_corner_basis}
\end{equation}
Here \(\leftrightarrow\) identifies each physical Pauli representative with the corresponding virtual Pauli operator.
Since there is no input virtual qubit, this step has only the ancilla
assignments:
\begin{equation}
    U^\uparrow_{0,0}Z_{\mathrm{anc},1}(U^\uparrow_{0,0})^\dagger=X_{0,0}{X}^{V_1},
    \qquad
    U^\uparrow_{0,0}Z_{\mathrm{anc},2}(U^\uparrow_{0,0})^\dagger=Z_{0,0}{Z}^{V_1}.
    \label{eq:cc_first_ancilla_map}
\end{equation}

Let \(U^{p_0,\alpha}_{a_1,a_2}\) denote the matrix elements of \(U^\uparrow_{0,0}\), where \(a_1,a_2\) label the ancilla inputs and \(p_0,\alpha\) label the physical and virtual outputs.
In the computational bases associated with the chosen Pauli operators, Eq.~\eqref{eq:cc_first_ancilla_map} gives
\begin{equation}
    (-1)^{a_1}U^{p_0,\alpha}_{a_1,a_2} = U^{p_0\oplus1,\alpha\oplus1}_{a_1,a_2},
    \qquad
    (-1)^{a_2}U^{p_0,\alpha}_{a_1,a_2} = (-1)^{p_0+\alpha}U^{p_0,\alpha}_{a_1,a_2},
    \label{eq:cc_unitary_map}
\end{equation}
where \(\oplus\) denotes addition modulo two.
The isometry is obtained by considering the column \(a_1=a_2=0\). 
The second relation in Eq.~\eqref{eq:cc_unitary_map} sets \(U^{0,1}_{0,0}=U^{1,0}_{0,0}=0\), while the first gives \(U^{0,0}_{0,0}=U^{1,1}_{0,0}=c\).
Unitarity normalizes this column, so \(2|c|^2=1\).
Choosing the overall phase so that \(c>0\) gives \(c=1/\sqrt2\).
We then obtain the local tensor:
\begin{equation}
    \bigl(A^\uparrow_{0,0}\bigr)^{p_0,\alpha}
    =U^{p_0,\alpha}_{0,0}
    =\frac{1}{\sqrt2}\delta_{p_0,\alpha},
    \qquad p_0,\alpha\in\{0,1\}.
    \label{eq:cc_first_tensor}
\end{equation}

We next process \(Q_{0,1}\). 
At this step, we carry forward the two stabilizers of \(f_{1,1}\) and encounter the two stabilizers of \(f_{0,2}\), whose support is \(\partial f_{0,2}=\{(0,1),(1,2),(0,3),(1,3)\}\). 
The four crossing generators define the two-qubit virtual space \(V_2\). 
We choose the following physical representatives for its Pauli operators.
\begin{equation}
    X_{1,2}X_{2,2} \longleftrightarrow X_1^{V_2},
    \qquad 
    X_{0,3}X_{1,3}X_{2,2} \longleftrightarrow X_2^{V_2},
    \qquad 
    Z_{0,3}Z_{1,2}Z_{1,3} \longleftrightarrow Z_1^{V_2},
    \qquad 
    Z_{1,2}Z_{2,2} \longleftrightarrow Z_2^{V_2}.
\end{equation}
We can confirm by direct calculations that they indeed satisfy the Pauli commutation relations.

We first determine the images of the input virtual operators \(X^{V_1}\) and \(Z^{V_1}\). 
Restricting their physical representatives to \(R_2\) gives
\begin{equation}
    \mathrm{res}_{R_2}\bigl(\underset{\leftrightarrow \ X^{V_1}}{\underline{\mathrm{res}_{R_1}(B_{f_{1,1}}^X)}}\bigr)=X_{1,2}X_{2,2} \longleftrightarrow X_1^{V_2},
    \qquad
    \mathrm{res}_{R_2}\bigl(\underset{\leftrightarrow \ Z^{V_1}}{\underline{\mathrm{res}_{R_1}(B_{f_{1,1}}^Z)}}\bigr) = Z_{1,2}Z_{2,2} \longleftrightarrow Z_2^{V_2}.
\end{equation}
Therefore, restoring the action on \(Q_{0,1}\), we have 
\begin{equation}
    U^\uparrow_{0,1} X^{V_1} (U^\uparrow_{0,1})^\dagger = X_{0,1} X_1^{V_2},
    \qquad
    U^\uparrow_{0,1} Z^{V_1} (U^\uparrow_{0,1})^\dagger = Z_{0,1} Z_2^{V_2}.
    \label{eq:cc_second_map}
\end{equation}

We next impose the new stabilizer conditions. 
From the physical representatives, we get 
\begin{equation}
    \mathrm{res}_{R_2}(B_{f_{0,2}}^X)=X_{1,2}X_{0,3}X_{1,3} \longleftrightarrow X_1^{V_2}X_2^{V_2},
    \qquad 
    \mathrm{res}_{R_2}(B_{f_{0,2}}^Z)=Z_{1,2}Z_{0,3}Z_{1,3} \longleftrightarrow Z_1^{V_2}.
\end{equation}
The ancilla assignments are then
\begin{equation}
    U^\uparrow_{0,1} Z_{\mathrm{anc},1} (U^\uparrow_{0,1})^\dagger = X_{0,1} X_1^{V_2} X_2^{V_2},
    \qquad
    U^\uparrow_{0,1} Z_{\mathrm{anc},2} (U^\uparrow_{0,1})^\dagger = Z_{0,1} Z_1^{V_2}.
    \label{eq:cc_second_ancilla_map}
\end{equation}

Let \(U^{p_1,\, \beta_1,\, \beta_2}_{\alpha,a_1,a_2}\) denote the matrix elements of \(U^\uparrow_{0,1}\), where \(\alpha\) labels the input virtual qubit, \(a_1,a_2\) label the ancillas, and \(p_1,\beta_1,\beta_2\) label the physical and virtual outputs.
We now set \(a_1=a_2=0\).
The assignments for \(Z^{V_1}\) and \(Z_{\mathrm{anc},2}\) in Eqs.~\eqref{eq:cc_second_map} and \eqref{eq:cc_second_ancilla_map} give
\begin{equation}
    (-1)^\alpha U^{p_1,\, \beta_1,\, \beta_2}_{\alpha,0,0} = (-1)^{p_1+\beta_2}U^{p_1,\, \beta_1,\, \beta_2}_{\alpha,0,0},
    \qquad
    U^{p_1,\, \beta_1,\, \beta_2}_{\alpha,0,0}=(-1)^{p_1+\beta_1}U^{p_1,\, \beta_1,\, \beta_2}_{\alpha,0,0}.
\end{equation}
Thus these entries vanish unless \(\beta_1=p_1\) and \(\beta_2=\alpha\oplus p_1\).
For each \(\alpha\), only the entries with output indices \((p_1,\beta_1,\beta_2)=(0,0,\alpha)\) and \((1,1,\alpha\oplus1)\) can be nonzero.
The assignment for \(Z_{\mathrm{anc},1}\) in Eq.~\eqref{eq:cc_second_ancilla_map} gives
\begin{equation}
    U^{p_1,\, \beta_1,\, \beta_2}_{\alpha,0,0}
    =
    U^{p_1\oplus1,\, \beta_1\oplus1,\, \beta_2\oplus1}_{\alpha,0,0}.
\end{equation}
This equates the two remaining entries in each column, so
\begin{equation}
    U^{p_1,\, \beta_1,\, \beta_2}_{\alpha,0,0}=c_\alpha\delta_{\beta_1,p_1}\delta_{\beta_2,\alpha\oplus p_1}.
\end{equation}
Finally, the assignment for the input operator \(X^{V_1}\) relates the two columns:
\begin{equation}
    U^{p_1,\, \beta_1,\, \beta_2}_{\alpha\oplus1,0,0}
    =U^{p_1\oplus1,\, \beta_1\oplus1,\, \beta_2}_{\alpha,0,0}.
\end{equation}
Substituting the preceding expression gives \(c_0=c_1=c\).
Unitarity normalizes each column, yielding \(2|c|^2=1\).
We choose the common overall phase so that \(c=1/\sqrt2\).
The local tensor is then given by
\begin{equation}
    \bigl(A^\uparrow_{0,1}\bigr)^{p_1,\, \beta_1,\, \beta_2}_{\alpha}
    =U^{p_1,\, \beta_1,\, \beta_2}_{\alpha,0,0}
    =\frac{1}{\sqrt2}\delta_{\beta_1,p_1}\delta_{\beta_2,\alpha\oplus p_1}.
    \label{eq:cc_second_tensor}
\end{equation}

At \(Q_{0,3}\), we carry forward the stabilizers of \(f_{1,1}\) and \(f_{0,2}\) and encounter those of \(f_{1,4}\), whose support is \(\partial f_{1,4}=\{(0,3),(1,3),(0,4),(2,4),(1,5),(2,5)\}\).
Since the first two faces are supported in rows \(y\leq3\), their stabilizers are available for pair extraction at this stage of the upward decomposition for \(C_{0|1}\). 
We then group their restrictions to \(R_3\) into two Pauli pairs that define the horizontal factor \(V^\uparrow_{C_{0|1},3}\).
The remaining qubit forms the vertical factor \(v_{0,4}\), so \(V_3\simeq V^\uparrow_{C_{0|1},3}\otimes v_{0,4}\).
The first factor is passed horizontally to the next column, and the second factor is passed vertically to the next row.

As discussed in Eq.~\eqref{eq:cc_neighbor_pairs}, the horizontal virtual qubits in \(V^\uparrow_{C_{0|1},3}\) are given by 
\begin{equation}
    \begin{aligned}
        \bigl(\mathrm{res}_{R_3}(B_{f_{1,1}}^X),\mathrm{res}_{R_3}(B_{f_{0,2}}^Z)\bigr) 
        &= (X_{1,2}X_{2,2},Z_{1,2}Z_{1,3}) 
        \longleftrightarrow (X_1^{V_3}, Z_1^{V_3}),\\
        \bigl(\mathrm{res}_{R_3}(B_{f_{0,2}}^X),\mathrm{res}_{R_3}(B_{f_{1,1}}^Z)\bigr) 
        &= (X_{1,2}X_{1,3},Z_{1,2}Z_{2,2}) 
        \longleftrightarrow (X_2^{V_3}, Z_2^{V_3}).
    \end{aligned}
\end{equation}
As in Eq.~\eqref{eq:cc_neighbor_generator_update}, we multiply each generator of \(f_{1,4}\) by the generator of the same Pauli type on \(f_{1,1}\). 
The restrictions of the resulting products to \(R_3\) define the Pauli pair on the vertical factor \(v_{0,4}\) as
\begin{equation}
    \begin{aligned}
    \mathrm{res}_{R_3}\bigl(B_{f_{1,1}}^X B_{f_{1,4}}^X\bigr)
    &= X_{1,2}X_{2,2}X_{1,3}X_{0,4}X_{2,4}X_{1,5}X_{2,5}
    \longleftrightarrow X_3^{V_3},\\
    \mathrm{res}_{R_3}\bigl(B_{f_{1,1}}^Z B_{f_{1,4}}^Z\bigr)
    &= Z_{1,2}Z_{2,2}Z_{1,3}Z_{0,4}Z_{2,4}Z_{1,5}Z_{2,5}
    \longleftrightarrow Z_3^{V_3}.
    \label{eq:cc_third_vertical_basis}
    \end{aligned}
\end{equation}

In this basis, the input virtual Pauli operators transform under \(U^\uparrow_{0,3}\) as follows:
\begin{equation}
    \begin{aligned}
        &U^\uparrow_{0,3} X_1^{V_2} (U^\uparrow_{0,3})^\dagger = X_1^{V_3},
        \qquad
        U^\uparrow_{0,3} Z_1^{V_2} (U^\uparrow_{0,3})^\dagger = Z_{0,3} Z_1^{V_3},\\
        &U^\uparrow_{0,3} X_2^{V_2} (U^\uparrow_{0,3})^\dagger = X_{0,3} X_1^{V_3} X_2^{V_3},
        \qquad
        U^\uparrow_{0,3} Z_2^{V_2} (U^\uparrow_{0,3})^\dagger= Z_2^{V_3}.
    \end{aligned}
    \label{eq:cc_third_input_map}
\end{equation}
The assignments for the two ancilla \(Z\) operators are
\begin{equation}
        U^\uparrow_{0,3} Z_{\mathrm{anc},1} (U^\uparrow_{0,3})^\dagger = X_{0,3} X_1^{V_3} X^{V_3}_3,
        \qquad
        U^\uparrow_{0,3} Z_{\mathrm{anc},2} (U^\uparrow_{0,3})^\dagger = Z_{0,3} Z_2^{V_3} Z^{V_3}_3.
    \label{eq:cc_third_ancilla_map}
\end{equation}
We now fix both ancillas to \(\lvert0\rangle\).
Let \(\beta_1,\beta_2\) label the input virtual bits, \(p_3\) the physical output bit, \(s_1,s_2\) the horizontal output bits, and \(\gamma\) the vertical output bit. 
The images of \(Z_1^{V_2}\) and \(Z_2^{V_2}\) require \(\beta_1=p_3\oplus s_1\) and \(\beta_2 = s_2\).
The image of \(Z_{\mathrm{anc},2}\) further requires \(p_3\oplus s_2\oplus\gamma=0\), giving \(\gamma=\beta_2\oplus p_3\).
Therefore, for fixed input bits \((\beta_1,\beta_2)\), the allowed outputs are \((p_3,s_1,s_2,\gamma) = (0,\beta_1,\beta_2,\beta_2)\) and \((1,\beta_1\oplus1,\beta_2,\beta_2\oplus1)\).
Since the image of \(Z_{\mathrm{anc},1}\) exchanges these two types of output by flipping \(p_3\), \(s_1\), and \(\gamma\), the corresponding amplitudes are equal.
Moreover, the image of \(X_1^{V_2}\) maps the output string \((0,\beta_1,\beta_2,\beta_2)\) to \((0,\beta_1\oplus1,\beta_2,\beta_2)\).
Similarly, the image of \(X_2^{V_2}\) maps \((1,\beta_1\oplus1,\beta_2,\beta_2\oplus1)\) to \((0,\beta_1,\beta_2\oplus1,\beta_2\oplus1)\).
The two maps then relate the input \((\beta_1,\beta_2)\) to the inputs \((\beta_1\oplus1,\beta_2)\) and \((\beta_1,\beta_2\oplus1)\), respectively, and the amplitude is therefore the same for all four inputs.
Normalizing each column and choosing the overall phase gives
\begin{equation}
    \bigl(A^\uparrow_{0,3}\bigr)^{p_3,s_1,s_2,\gamma}_{\beta_1, \, \beta_2}
    =
    \frac{1}{\sqrt{2}}
    \delta_{s_1,\,\beta_1\oplus p_3}
    \delta_{s_2,\,\beta_2}
    \delta_{\gamma,\,\beta_2\oplus p_3}.
    \label{eq:cc_third_tensor}
\end{equation}

We repeat this construction column by column, alternating the sweep direction. 
Any remaining stabilizer signs can be fixed as in the main text, yielding an exact alt-isoTNS representation of the target state.

We close by deriving an explicit upper bound on the vertical bond dimension for an upward sweep, counting the two contributions to \(v_{x,y}\) in turn.
The first comes from generators left unpaired on \(C_{x-1|x,\geq y}\) and \(C_{x|x+1,<y}\).
On each segment, the right restrictions of the unpaired generators commute with those of all generators on the same segment.
By the nearest-neighbor relations derived from Eq.~\eqref{eq:cc_restricted_commutation}, only the adjacent face outside the segment can supply their missing Pauli partners.
Its two generators can complete at most two independent Pauli pairs, so each segment contributes at most two independent unpaired generators to \(v_{x,y}\).
The second contribution comes from at most two faces that cross both \(F^\uparrow_{x,y}\) and \(H_{y-1|y}\), each supplying two stabilizer generators.
Away from the leftmost column, these two contributions give at most eight generators. 
In the leftmost column, there is no cut to the left, so the first contribution is at most two generators. 
Even when \(Z_{\mathrm{log}}\) is included, the total is therefore at most seven generators.
Thus, \(v_{x,y}\) carries at most four virtual qubits, and the same bound holds for a downward sweep.
The bond dimensions of the resulting alt-isoTNS satisfy \(\chi_{\mathrm{h}}\leq 8\) and \(\chi_{\mathrm{v}}\leq 16\), independently of system size.

\makeatletter
\let\NAT@bibsetnum\NATx@bibsetnum
\let\thebibliography\NAT@thebibliography
\let\endthebibliography\endNAT@thebibliography
\makeatother
\putbib[\jobname Notes,bibtex]
\end{bibunit}

\end{document}